\documentclass[11pt]{article}
\input{glyphtounicode}
\usepackage[T1]{fontenc}
\usepackage{lmodern}
\usepackage[margin=1in]{geometry}
\usepackage{amsmath,amssymb}
\usepackage{graphicx}
\usepackage{booktabs}
\usepackage{xcolor}
\usepackage[labelsep=period,font=small]{caption}
\usepackage{authblk}
\usepackage[colorlinks=true,allcolors=blue,pdfencoding=auto]{hyperref}
\usepackage{orcidlink}
\hypersetup{pdftitle={Eighty years of computing and billions of years of evolution: time is information},pdfauthor={Li Gan, Stéphane Ouvry}}

\newif\ifmarkup
\markupfalse
\ifmarkup
  \newcommand{\newtext}[1]{{\color{red}#1}}
  \newenvironment{newtextblock}{\color{red}}{}
\else
  \newcommand{\newtext}[1]{#1}
  \newenvironment{newtextblock}{}{}
\fi

\newcommand{\be}{\begin{equation}}
\newcommand{\ee}{\end{equation}}
\newcommand{\C}{{\rm C}}
\newcommand{\Si}{{\rm Si}}

\title{Eighty years of computing and billions of years of evolution{: time is information}}
\author[1]{Li Gan\,\orcidlink{0000-0002-4729-1939}\thanks{li.gan92@gmail.com}}
\author[2]{Stéphane Ouvry\thanks{stephane.ouvry@universite-paris-saclay.fr}}

\affil[1]{G2Q Computing, 20154 Milano, Italy}
\affil[2]{LPTMS, CNRS, Université Paris-Saclay, 91405 Orsay Cedex, France}
\date{\today}

\begin{document}

\maketitle

\begin{abstract}
We propose that the functional information accumulated by an evolving lineage depends only on the number of sequential elementary steps it has performed, whatever its substrate, biochemical or electronic. Time measured in units of the elementary step then plays the role of information, in the sense that a given amount of time, counted in steps, generates a given amount of information. Biological evolution needed billions of years to produce human intelligence, based on carbon and DNA, while digital intelligence, based on silicon \newtext{and bits}, took part in a formally verified proof of the Riemann hypothesis some eighty years after the first electronic computer. If the two forms of intelligence carry comparable amounts of information, the two lineages should have performed comparable numbers of steps. Indeed, leading processors have run about $3\times10^{18}$ sequential clock cycles since 1945, which at 10 to 100~ms per biochemical step corresponds to $10^{9}$ to $10^{10}$ years, comparable to the age of the last universal common ancestor of all life. Independently of where the two histories start, genomes, chips and software double their complexity in about $3\times10^{17}$ steps (for a typical biochemical step), while their doubling times differ by a factor of $10^8$. The hypothesis predicts that progress saturates as parallel width grows, so that the recent growth of computing power through parallelism should bring diminishing returns.
\end{abstract}

\section{Introduction}

Human intelligence is the product of biological evolution, a process of random variation and selection acting on genomes over several billion years. Machine intelligence is the product of digital computing and appeared within a single human lifetime. The first general-purpose electronic computer, ENIAC, was put to work in December 1945. \newtext{Some eighty years later, in November 2026, Levent Alp\"oge announced a verified Lean proof of the Riemann hypothesis found together with Anthropic's Claude \cite{RH}; that same day, he and Tristan Buckmaster also posted an AI-assisted claim to have solved the unforced Navier--Stokes problem \cite{NS_unforced}, following OpenAI's claimed solution for the forced case in September \cite{NS}.} Machines have thus {played a decisive role in tackling some of the most famous open problems in mathematics}.

The amount of arithmetic behind these systems is large. A recent article in \emph{The New York Times} \cite{NYT}, based on estimates by Epoch AI, puts the training of GPT-1 in 2018 at $1.8\times10^{19}$ additions and multiplications and that of GPT-6 Astra in 2026 at nearly $10^{27}$. It is tempting to compare such numbers with the computation performed by biological evolution, but the comparison fails at once. The biosphere contains about $5\times10^{37}$ base pairs of DNA \cite{Lan}. If only one part in a million of it were being copied or transcribed at any time, at a few tens of nucleotides per second, the biosphere would perform more than $10^{33}$ elementary operations per second, and more than $10^{48}$ since the origin of life. All digital computers together have performed of order $10^{30}$ to $10^{31}$ operations since 1945, as one finds by extrapolating the inventory of Hilbert and L\'opez at its own growth rate \cite{HL}. Counted by total work, biology did at least $10^{17}$ times more computation than silicon, and yet the two produced systems of comparable capability. Total work is not the quantity that sets the time scale.

We explore here a different way to relate the two histories, based on the idea that time is information. A given amount of time generates a given amount of information, so that the information stored in human DNA measures the time that evolution needed to produce it. If the amounts of information required for intelligence are comparable in a human being and in a machine, the times needed to produce them should also be comparable, provided each is measured with the appropriate clock. The two durations, a few billion years and eighty years, differ by a factor of $10^7$ to $10^8$. What sets this factor? Our answer is that it is the ratio between the duration of an elementary biochemical step and the mean duration of a processor clock cycle over the history of computing.

\newtext{A match between two durations could be a coincidence, and it depends on where each history is taken to start. We therefore also compare rates. If {the same function relates} information to the number of steps, two lineages that grow exponentially must double their information in the same number of steps. Functional genome length and two measures of digital complexity, the number of transistors on a chip and the size of the Linux kernel, double in comparable numbers of steps, between $2$ and $4\times10^{17}$ for a typical biochemical step of 50~ms, although the doubling time is 376 million years in one case and two to four years in the other.}

The purpose of this paper is to make the proposal precise and to confront it with numbers. In Section~\ref{sec:time} we formulate it as a law of corresponding states, in which the information accumulated by an evolving lineage depends on time only through the number of sequential elementary steps, and we explain why sequential depth is the natural variable. Section~\ref{sec:clocks} estimates the two clocks. Section~\ref{sec:resc} shows that eighty years of computing correspond to one to ten billion years of biochemical time. Eighty years is the historical span of the digital lineage, but most of its clock cycles were executed after 2005, so that in machine time it is only about 25 years old. Section~\ref{sec:checks} contains two consistency checks, one on information content and one on the rate at which complexity doubles, and Table~\ref{tab:sum} at its end summarizes the numbers for the two lineages. Section~\ref{sec:obj} collects the weak points of the argument, \newtext{Section~\ref{sec:pred} states predictions by which the hypothesis can be tested,} and Section~\ref{sec:concl} contains our conclusions.

\section{Time as information}\label{sec:time}

Consider a lineage, namely a chain of physical systems each of which is produced by the previous one and inherits information from it. In biology the lineage is the sequence of cells leading from the first replicators to a present-day organism. In computing it is the sequence of machines, programs and trained models, each designed, compiled or trained with the help of earlier ones. Let $\tau$ be the duration of an elementary step of the substrate, by which we mean the typical duration of the operations through which the substrate copies, reads or transforms stored information. For a cell this is the addition of one nucleotide by a polymerase, of one amino acid by a ribosome, or the catalytic cycle of a typical enzyme. For a processor it is a clock cycle. After a time $t$ the lineage has performed
\be
N(t)=\int_0^t\frac{dt'}{\tau(t')}
\nonumber
\ee
sequential steps, where we allowed the step duration to change with time, as it did for computers.

The number $N$ measures the age of a lineage in units of its elementary step, not the depth of a single computation. Both lineages are made of episodes linked by stored information. In biology each generation starts again from a single cell, and the genome carries the information accumulated by selection from one generation to the next. In computing the episodes are machines, programs and training runs, linked by designs, code, data and weights. A frontier training run of several months \cite{NYT} at a clock of about 2~GHz has a sequential depth of order $10^{16}$ cycles, about one percent of the value of $N_\Si$ found in Section~\ref{sec:clocks}, much as a single generation is a small part of the biological lineage. $N$ is thus the number of sequential steps available to a lineage, an upper bound on the depth of the computation it actually performs.

Our hypothesis is that the functional information $I$ accumulated along the lineage depends on time only through $N$,
\be
I=F(N),
\label{IF}
\ee
with an increasing function $F$ that is the same for all substrates. This is reminiscent of the law of corresponding states for fluids, according to which different substances obey the same equation of state once pressure, volume and temperature are expressed in units of their critical values. Here different substrates are assumed to follow the same evolution once time is expressed in units of their own elementary step. If (\ref{IF}) holds, two lineages that have reached the same information have performed the same number of steps. Taking the biochemical step $\tau_\C$ constant, their ages are related by
\be
t_\C=\tau_\C\, N_\Si,~~~~~~N_\Si=\int_0^{t_\Si}\frac{dt}{\tau_\Si(t)},
\label{main}
\ee
where C refers to carbon and Si to silicon. For constant step durations this reduces to $t_\C/t_\Si=\tau_\C/\tau_\Si$, which is the rescaling we are after.

The number $N$ is closely related to the logical depth introduced by Bennett \cite{Ben}, defined as the running time of the fastest among the nearly shortest programs that produce a given object. Bennett showed that depth obeys a slow growth law. A process that starts from shallow initial conditions cannot, except with small probability, produce an object much deeper than the number of steps it has run, and he pointed to living organisms as objects whose depth records a long causal history. Roughly speaking, $N$ bounds the depth that a lineage can have produced, and our hypothesis amounts to assuming that evolution, on any substrate, comes within a universal factor of this bound. In this sense time is information, {since functional information requires depth and depth is counted in steps}. The formal proof of the Riemann hypothesis is an example. Its compact version has 76\,000 lines \cite{RH}, while finding it took a long computation by humans and machines, so that in Bennett's sense it is a comparatively short object of great depth. Physics bounds the number of steps that can be taken per unit time. A system of average energy $E$ above its ground state can pass through at most \newtext{$2E/(\pi\hbar)$} mutually orthogonal states per second \cite{ML,Lloyd}, and erasing one bit dissipates at least $k_BT\ln 2$ \cite{Lau}. Biological and digital steps are many orders of magnitude away from these limits, so the limits do not set the clocks. They do express a general fact. Information processing is measured by a number of elementary operations, and time enters through the rate at which these operations occur.

Why sequential steps, rather than the total number of operations? Because both evolution and learning are iterative. Each round of selection acts on the survivors of the previous round, and each gradient update acts on the parameters produced by the previous update. Parallel resources, which we shall call width, help only up to a point. In asexual populations beneficial mutations compete for fixation, and this clonal interference makes the speed of adaptation grow only logarithmically with population size \cite{GL,DF}. Haldane showed that selection can substitute genes at a limited rate, fixed by the reproductive excess that a population can afford \cite{Hal}, and Kimura translated this cost of selection into a rate of accumulation of genetic information of about 0.29 bits per generation, or about $10^8$ bits since the beginning of the Cambrian \cite{Kim}. Related speed limits were derived by Worden \cite{Wor} and, for sexual populations, by MacKay \cite{Mac}. In the training of neural networks the gradient noise scale sets the largest useful batch size \cite{McC}. Beyond it, more data processed in parallel no longer reduces the number of sequential updates needed to reach a given loss, and at fixed model size the loss decreases as a power of the minimal number of such updates \cite{Kap}. In both cases, once the width is saturated, progress is limited by the number of sequential rounds. The two lineages differ enormously in width. The biosphere contains 4 to $6\times10^{30}$ prokaryotic cells alone \cite{Whit}, while a frontier training run uses of order $10^5$ processors \cite{NYT}, and the design of computers has been the work of a comparatively small number of engineers. The hypothesis does not require the widths to be equal, only that both are saturated. Clonal interference already limits the adaptation of asexual populations far smaller than the biosphere \cite{GL,DF}, and large training runs are usually set up near the critical batch size \cite{McC,Kap}. Human engineering shows a similar saturation, summarized in Brooks's observation that adding people to a late software project makes it later \cite{Brooks}. The hypothesis (\ref{IF}) is therefore at least not unreasonable for the systems of interest. These arguments concern sequential rounds, generations or updates. Which sequential unit sets the pace is a separate question, to which we return in Section~\ref{sec:obj}.

\section{The two clocks}\label{sec:clocks}

\subsection{Carbon}

Table~\ref{tab:bio} lists the rates of the main steps by which a cell handles genetic information. The median turnover number of enzymes, over about two thousand enzymes in the BRENDA database, is about 10 per second, and enzymes of central carbon metabolism {have a median of about 80 per second} \cite{BE,MP}. Messenger RNA is synthesized by RNA polymerase II at 50 to 100 nucleotides per second in mammalian cells, eukaryotic replication forks copy DNA at 4 to 40 nucleotides per second, and eukaryotic ribosomes add 3 to 10 amino acids per second \cite{MP}. Eukaryotic cells, which carry the lineage of interest over the last two billion years, take between 10 and 300~ms per step, and the geometric mean of the representative eukaryotic rates of Table~\ref{tab:bio} is close to 20 per second. We shall therefore use
\be
\tau_\C\simeq 50~{\rm ms},~~~~~~10~{\rm ms}<\tau_\C<100~{\rm ms}.
\label{tauC}
\ee
Bacteria are faster, especially in replication. If the biochemical step was shorter during the prokaryotic first half of the history, $t_\C$ in (\ref{main}) would be lower, by a factor of up to about two for the bacterial rates of Table~\ref{tab:bio}. Neurons fire at most a few hundred times per second \cite{Bos}, so a neural step is somewhat shorter than a biochemical one.

\begin{table}[t]
\centering
\begin{tabular}{lcc}
\toprule
Step & Rate & Duration \\
\midrule
Enzymatic turnover, median over enzymes & $\sim 10$~s$^{-1}$ & 100~ms \\
Enzymes of central carbon metabolism, median & $\sim {80}$~s$^{-1}$ & {13}~ms \\
Transcription, RNA polymerase II (mammals) & 50 to 100~nt/s & 10 to 20~ms \\
Replication fork (eukaryotes) & 4 to 40~nt/s & 25 to 250~ms \\
Translation (eukaryotes) & 3 to 10~aa/s & 100 to 330~ms \\
\midrule
Replication ({\it E.~coli}) & $\sim 600$~nt/s & 1.7~ms \\
Transcription ({\it E.~coli}) & 40 to 80~nt/s & 12 to 25~ms \\
Translation ({\it E.~coli}) & $\sim 20$~aa/s & 50~ms \\
\midrule
Neuron, peak firing rate & $\sim 200$~Hz & 5~ms \\
\bottomrule
\end{tabular}
\caption{Rates of elementary steps in cells and the corresponding step durations. The eukaryotic rows are representative of the lineage leading to humans over the last two billion years. Data from Refs.~\cite{BE,MP,Bos}.}
\label{tab:bio}
\end{table}

The origin of this time scale is thermal activation. In transition state theory a rate $k$ is related to an effective free energy barrier $\Delta G$ by \cite{Eyr}
\be
k=\frac{k_BT}{h}\,e^{-\Delta G/(k_BT)}.
\nonumber
\ee
At body temperature $k_BT/h\simeq 6.5\times10^{12}$~s$^{-1}$, and rates between 10 and 100 per second correspond to barriers of about 25 to 27~$k_BT$, or 15 to 17~kcal/mol. The slowness of the biochemical clock is a Boltzmann factor of order $e^{-26}$.

\newtext{Both encounters and barrier crossings are driven by Brownian motion \cite{Ein}. A small molecule diffuses over its own size in less than a nanosecond and a protein in about a microsecond, much faster than $\tau_\C$, so the steps are slow because reactants are dilute and barriers are high. With a diffusion-limited association rate of about $10^9$~M$^{-1}$s$^{-1}$ \cite{Smo,MP}, a partner present at 0.1 to 1~$\mu$M is met once every 1 to 10~ms. In Kramers' theory the crossing of a barrier is Brownian motion in a field of force, with a prefactor set by friction rather than by $k_BT/h$ \cite{Kra}, which changes the barriers quoted above by a few $k_BT$ but not the conclusion.}

\subsection{Silicon}

\begin{figure}[t]
\centering
\includegraphics[width=\textwidth]{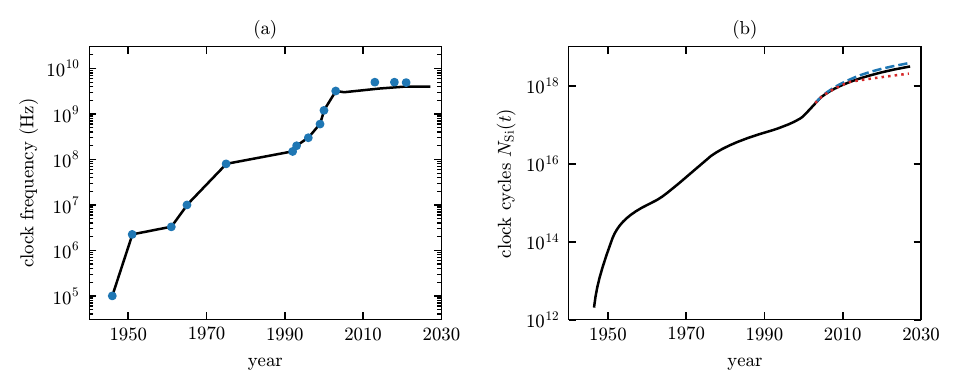}
\caption{(a) Clock frequency of leading processors since ENIAC. Dots are individual machines \cite{IPS}. The line follows the data up to 2003 and takes a clock between 3 and 4~GHz afterwards. (b) Cumulative number of sequential clock cycles $N_\Si(t)$. The solid line integrates the line of panel (a) and ends at $3.1\times10^{18}$. The dashed line uses the fastest processors {of panel (a)} after 2003 and ends at $3.8\times10^{18}$. The dotted line uses the clock of graphics processors after 2012 and ends at $2.0\times10^{18}$.}
\label{fig:clock}
\end{figure}

The clock of a digital processor is the period of the oscillator that synchronizes its logic. Figure~\ref{fig:clock}(a) shows the clock frequency of leading machines since ENIAC, whose basic clock ran at 100~kHz \cite{IPS}. The frequency rose by more than four orders of magnitude until about 2005 and has stayed between 3 and {6}~GHz since then. The plateau marks the end of the scaling rules of Dennard and collaborators \cite{Den}. Until then smaller transistors were also faster at constant power density. Afterwards power density limited the clock, and the growth of computing power came from width, that is from more cores and more processors working in parallel. The electronic clock is set by different physics, namely the time needed to charge the capacitances of transistors and wires and, since about 2005, the rate at which heat can be removed from a chip. Within the hypothesis of Section~\ref{sec:time} only the clock of the lineage enters $N$, and width does not.

Integrating the clock frequency $1/\tau_\Si(t)$ from December 1945 to the end of 2026 along the line of Fig.~\ref{fig:clock}(a), with logarithmic interpolation between the points, gives
\be
N_\Si=\int \frac{1}{\tau_\Si(t)}\,dt\simeq 3\times10^{18}.
\label{NSi}
\ee
The value is $3.1\times10^{18}$ for the line of Fig.~\ref{fig:clock}(a), $3.8\times10^{18}$ for the fastest processors listed, and $2.0\times10^{18}$ if after 2012 one uses the clock of graphics processors, between 1.5 and 2~GHz. About 80\% of $N_\Si$ was accumulated after 2005 and 60\% after 2012, as shown in Fig.~\ref{fig:clock}(b). In effect the digital lineage is about 25 years old in units of a 4~GHz clock, and the mean clock period over the whole history is $t_\Si/N_\Si\simeq \newtext{0.83}$~ns. Modern cores complete several instructions in each cycle. These instructions are executed in parallel, so they add to width and not to depth, and we count cycles rather than instructions.

\section{Eighty years and a few billion years}\label{sec:resc}

Inserting (\ref{tauC}) and (\ref{NSi}) in (\ref{main}) we find
\be
t_\C=\tau_\C\,N_\Si\simeq 5\times10^9~{\rm years}
\label{result}
\ee
for $\tau_\C=50$~ms, and Table~\ref{tab:resc} gives $t_\C$ for other values of the two parameters. Over the range (\ref{tauC}) the equivalent biological time goes from about $10^9$ to $10^{10}$ years. Equivalently, $t_\C/t_\Si=\tau_\C/\newtext{0.83}~{\rm ns}$, so that on average each calendar year of computing has counted for $1.2\times10^7$ to $1.2\times10^8$ years of biological evolution.

\begin{table}[t]
\centering
\begin{tabular}{lcccc}
\toprule
 & $\tau_\C=10$~ms & $\tau_\C=20$~ms & $\tau_\C=50$~ms & $\tau_\C=100$~ms \\
\midrule
$N_\Si=2.0\times10^{18}$ & \newtext{0.63} & 1.3 & 3.2 & \newtext{6.3} \\
$N_\Si=3.1\times10^{18}$ & 0.98 & 2.0 & 4.9 & 9.8 \\
$N_\Si=3.8\times10^{18}$ & 1.2 & 2.4 & \newtext{6.0} & 12 \\
\bottomrule
\end{tabular}
\caption{Equivalent biological time $t_\C=\tau_\C N_\Si$, in billions of years, for the three estimates of $N_\Si$ of Fig.~\ref{fig:clock}(b) and several durations of the biochemical step.}
\label{tab:resc}
\end{table}

The history of life provides the target. Life was present on Earth at least 3.5 billion years ago, and a recent phylogenetic analysis dates the last universal common ancestor of all living organisms to about 4.2 billion years ago \cite{Moody}. Eukaryotic cells were present 1.8 billion years ago, animals appeared before 0.6 billion years ago, and the Cambrian radiation of animal body plans began 0.54 billion years ago. The typical value (\ref{result}) is comparable to the full age of the biological lineage. A time of $10^9$ years, which corresponds roughly to the history of complex multicellular life, requires $\tau_\C\simeq 10$~ms, the duration of a step of RNA polymerase II. We regard the closeness of (\ref{result}) to the age of the last common ancestor as fortuitous at the level of a factor of two. The agreement in order of magnitude is the \newtext{first} result of this paper. It means that the seven or eight orders of magnitude separating eighty years from one or a few billion years are accounted for, within the uncertainty of the estimate, by the ratio of the two clocks. \newtext{Section~\ref{sec:doubling} gives a second result, which does not depend on the starting points of the two histories.}

The factor of $10^7$ to $10^8$ is of the same order as the ratio, often quoted, between the peak firing rate of neurons, about 200~Hz, and the clock of a processor, about 2~GHz \cite{Bos}. This is natural, since neurons, polymerases and enzymes rely on the same kind of thermally activated molecular transitions. What is not natural is that the ratio of the two clocks, fixed by chemistry on one side and by the engineering of heat removal on the other, should match the ratio of two durations fixed by the history of the Earth and by the history of technology. This is what makes the agreement worth noticing.

To illustrate what (\ref{main}) implies, one may map the digital calendar onto the biological one. With the calibration $t_\C=10^9$ years, the year 2005 falls 0.8 billion years ago, the year 2012, when deep convolutional networks started the present wave of machine learning, falls 0.56 billion years ago, close to the Cambrian radiation, and the release of ChatGPT at the end of 2022 falls 160 million years ago. We attach no weight to such correspondences, which depend on the calibration and on the choice of milestones. They do show how much evolutionary time the hypothesis assigns to one year of computing \newtext{at 4~GHz}, between 40 and \newtext{200} million years for $\tau_\C$ between 10~ms and {the typical value of} 50~ms.

\section{Two checks}\label{sec:checks}

\subsection{Information content}

{The proposal assumes that the functional information $I$ of (\ref{IF}) produced by the two histories is comparable. Since $I$ cannot be measured directly, we estimate it from stored information.} The human genome has $3.1\times10^9$ base pairs, or $6.2\times10^9$ bits. About 10.7\% of it, 332 million bases, is conserved across placental mammals and is therefore under selection \cite{Chr}. This gives about $7\times10^8$ bits of selected information, comparable to the $10^8$ bits that Kimura estimated to have accumulated since the Cambrian \cite{Kim}. The parameter counts of the largest language models are not published. Publicly discussed estimates are of order $10^{12}$, and controlled experiments show that a language model stores at most about 2 bits of knowledge per parameter \cite{AZL}, which gives $10^{12}$ to $10^{13}$ bits. The adult human brain has $10^{14}$ to $10^{15}$ synapses, and if each carries the 4.7 bits measured for hippocampal synapses \cite{Bar}, the total is of order $10^{15}$ bits. A large model thus lies between the genome and the brain.

The comparison is ambiguous because a human being carries information at two levels, a compact program in the genome and a much larger store of learned information in the synapses. A model similarly consists of an architecture and training code on one side and of learned weights on the other. Most of what a human or a model learns comes from its environment, and in both cases much of it comes from human culture. What evolution had to produce is the capacity to learn, written in a compact program. At the level of learned information, model and brain differ by about two orders of magnitude.

How sensitive is the conclusion to this mismatch? Digital information has grown roughly exponentially while the clock has stayed nearly constant, so a mismatch in information changes $N_\Si$ moderately. If we demand that the model contain as much information as the genome, about $10^9$ bits, the relevant date moves back to early 2019, when a language model with $1.5\times10^9$ parameters was announced \cite{GPT2}, and $N_\Si$ decreases from $3.1\times10^{18}$ to $2.1\times10^{18}$. Equal information and comparable capability give the same order of magnitude for $N_\Si$.

\subsection{Doubling depth}\label{sec:doubling}

A second check does not depend on the starting points of the two histories. Sharov found that the length of functional non-redundant DNA in genomes has grown \newtext{roughly exponentially from prokaryotes to mammals \cite{Sha}, and Sharov and Gordon put the doubling time at about 376 million years \cite{SG}. This single exponential is a fit to a handful of groups of organisms and cannot be extrapolated to the origin of life. It would place the origin about 10 billion years ago, before the formation of the Earth \cite{Sha,SG}, while the last universal common ancestor already had a genome of at least 2.5 megabases \cite{Moody}. We use it only as a rough empirical rate for the eukaryotic part of the lineage.} With $\tau_\C=50$~ms this is $2.4\times10^{17}$ steps per doubling, \newtext{and over the whole range (\ref{tauC}) it is $1.2\times10^{17}$ to $1.2\times10^{18}$}. On the digital side, the number of transistors on a chip has grown exponentially since the 1960s, as anticipated by Moore \cite{Moo}, doubling every two to three years. At a 4~GHz clock this corresponds to $2.5\times10^{17}$ to $3.8\times10^{17}$ cycles per doubling. Transistor count is, however, in part a measure of width, since a large chip repeats identical cores and memory cells, and it overestimates the information in a design. A software measure is less affected by repetition. The Linux kernel grew from 176\,000 lines of code in 1994 to {41 million in 2026} \cite{Linux}, almost eight doublings during which the leading processors executed ${3.0}\times10^{18}$ cycles, or ${3.8}\times10^{17}$ cycles per doubling. If (\ref{IF}) holds in a regime of exponential growth, the number of steps per doubling, which we call the doubling depth, must be the same for the two lineages. Functional genome length, transistor count and lines of code are crude proxies for information, but the three doubling depths agree within a factor of two \newtext{for the typical biochemical step}, while the doubling times differ by a factor of $10^8$. The training compute of machine learning systems, which doubled every six months after 2010 \cite{Sev}, grew mostly through width and is not a measure of the information held by the trained systems.

Before 2005, when clocks were slower, transistor counts {and the size of the Linux kernel} doubled in fewer cycles. In that period the clock was not the only factor that set the pace of digital progress, a point to which we return in the next section. Table~\ref{tab:sum} collects the numbers of the two lineages.

\begin{table}[t]
\centering
\small
\begin{tabular}{lll}
\toprule
 & Carbon & Silicon \\
\midrule
Elementary step $\tau$ & 10 to 100~ms, typically 50~ms & 0.25~ns today, \newtext{0.83}~ns on average \\
Age of the lineage $t$ & about $4\times10^9$ years & 81 years, 25 years at 4~GHz \\
Sequential steps $N$ & about $3\times10^{18}$ at 50~ms & about $3\times10^{18}$ \\
Total elementary operations & more than $10^{48}$ & $10^{30}$ to $10^{31}$ \\
Width & $4$ to $6\times10^{30}$ prokaryotic cells & $\sim10^5$ processors per run \\
Sequential rounds & $10^9$ to $10^{12}$ generations & $10^5$ to $10^6$ updates per run \\
Stored information (bits) & genome $7\times10^8$, brain $\sim10^{15}$ & weights $10^{12}$ to $10^{13}$ \\
Doubling time of complexity & 376 million years & 2 to 4 years \\
Steps per doubling & \newtext{$2.4\times10^{17}$ at 50~ms} & $2.5$ to $3.8\times10^{17}$ \\
\bottomrule
\end{tabular}
\caption{Summary of the two lineages. The carbon lineage is counted from the last universal common ancestor and the silicon lineage from ENIAC. Doubling times refer to functional genome length for carbon and to transistor count and lines of code for silicon.}
\label{tab:sum}
\end{table}

\section{Objections}\label{sec:obj}

The argument has several weak points, which we discuss in turn.

The first is that the elementary step is not uniquely defined. We took it to be the typical operation by which the substrate copies, reads or transforms stored information, a polymerase or enzyme step in a cell and a clock cycle in a processor. Other choices are possible. If one counts generations in biology and optimizer updates in machine learning, the sequential rounds of Section~\ref{sec:time}, one finds of order $10^9$ to $10^{12}$ generations along the human lineage and $10^5$ to $10^6$ updates in the training of a large model, and no agreement at all. The hypothesis thus singles out the microscopic steps. We cannot offer a mechanism for this, but there is an empirical hint. In Sharov's data the doubling time of functional genome length is roughly constant \newtext{over the history of eukaryotes \cite{Sha,SG}}, while generation times grew by several orders of magnitude, from hours or days in \newtext{single cells} to years in large animals. If generations set the pace, genome growth would have slowed accordingly, which it did not, whereas the biochemical step changed comparatively little. The same remark applies to the observation that a gradient update takes billions of clock cycles while a bacterial generation takes millions of polymerase steps. The number of microscopic steps per round varies widely between systems and over time, and the round does not seem to set the pace. Within biology alone a clock tied to the biochemical step cannot be told apart from one tied to calendar time, since $\tau_\C$ changed little, and it is the comparison with silicon that favours steps. If the hypothesis is correct, microscopic steps are the units in which evolution keeps time.

The second is that the digital clock did not set the pace of progress before 2005. Computers did not design themselves. Each generation of machines was designed by engineers, and Moore's law advanced in calendar time, at the pace of industrial cycles, rather than in cycles of the machines. The comparison is cleanest after 2005, when the clock is nearly constant and calendar time is proportional to $N_\Si$. Most of $N_\Si$ was in any case accumulated in this period.

The third is that digital evolution was not blind. Engineers designed the hardware and the algorithms, and language models learn from text written by humans. In Bennett's terms, copying a deep object is fast, so a model trained on human text inherits depth produced by biological and cultural evolution \cite{Ben}. To the extent that this is so, the eighty years of computing are not an independent emergence but a transfer of information from carbon to silicon, and the comparison measures how fast silicon can absorb information rather than how fast it can create it. Part of this objection applies to humans as well, since a child also learns from language and texts produced by others, and evolution only had to produce the capacity to learn. The architecture and training methods of models, however, were designed by humans, and there the objection stands. The proof of the Riemann hypothesis shows both sides of the question. It was found under human guidance, yet about 122\,000 of the 300\,000 lines of its readable formal version are classed as new, containing a new argument that could not have been copied from the training data \cite{RH}.

The fourth concerns the domain of validity of (\ref{IF}), which cannot include every evolving system. Human culture runs on neurons, whose clock is close to the biochemical one, yet its complexity, measured by the number of publications or patents, doubles every twenty years or so \cite{SG}. Counted in neural steps this is more than six orders of magnitude faster than the growth of genomes. Two remarks may reduce the tension. Publication and patent counts measure output, which grows with the number of people at work, that is with width, more than they measure accumulated information. Culture also does not build its own substrate but stores information in brains and media that biology and technology provide. The distinction can be made sharper with von Neumann's theory of self-reproducing automata \cite{vN}. A self-reproducing system contains a description of itself and a constructor that builds a new system from the description. In a cell the description is the genome and the constructor is the machinery of transcription and translation, and both are products of the lineage. In computing, designs and code play the role of the description, and fabrication plants, design software and compilers play the role of the constructor. These are not built by computers alone, but computers take a growing part in their design, and language models now take part in writing software. Culture has descriptions, books and other records, but its constructor, the human brain, is built by biology. This suggests that (\ref{IF}) applies to lineages in which both the description and the constructor are products of the lineage itself. We have no derivation of such a restriction, and we regard it as the main conceptual gap in the proposal.

Finally, the agreement might be a coincidence. The ratio of the two historical durations and the ratio of the two clocks are both of order $10^7$ to $10^8$, and nothing in our argument fixes either of them independently. A match between two such numbers within an order of magnitude is suggestive but not compelling. \newtext{The hypothesis can, however, be tested, as we discuss in the next section.}

\begin{newtextblock}
\section{Predictions}\label{sec:pred}

The hypothesis can fail, and it is easiest to test where the clock and the width can be varied independently, as in experiments of digital evolution \cite{Avida} and in the training of neural networks. We list three predictions.

First, the number of sequential steps needed to reach a given capability should stop decreasing once the width exceeds a saturation value. Both lineages show signs of this, in the logarithmic dependence of the speed of adaptation on population size \cite{GL,DF} and in the critical batch size beyond which larger batches no longer reduce the number of updates \cite{McC}. In digital evolution one can count the sequential steps a population needs to evolve a given complex function, such as the logic functions studied in Ref.~\cite{Avida}, for increasing population sizes. If this number kept falling in proportion to the population size, the hypothesis would be false.

Second, at saturated width a faster clock should do more for the progress of a lineage than a proportionally larger number of processors, since more processors add almost no sequential steps.

Third, the training compute of machine learning, which doubled every six months after 2010 \cite{Sev} while clocks stayed {nearly constant}, grew mostly through width, and its growth should bring diminishing returns. The power-law dependence of the loss on compute \cite{Kap} shows diminishing returns of this kind, although by itself it does not separate width from depth. An obvious objection is that language models progressed fast in recent years, while their training compute grew mostly through width. However, diminishing returns do not exclude fast progress when compute grows fourfold per year, and part of the recent progress of language models comes from absorbing information produced by humans, as discussed in Section~\ref{sec:obj}. If the hypothesis is correct, the progress of machine intelligence is limited by sequential depth rather than by total computation.
\end{newtextblock}

\section{Conclusions}\label{sec:concl}

We have formulated the proposal that time is information as a law of corresponding states, in which the information accumulated by an evolving lineage depends only on the number of sequential elementary steps, and we have confronted it with the two known histories that led to intelligence, {carbon-based and silicon-based}, the second of which has just produced, under human guidance, a formally verified proof of the Riemann hypothesis. Eighty years of computing amount to about $3\times10^{18}$ sequential clock cycles. At 10 to 100~ms per biochemical step the same number of steps takes $10^9$ to $10^{10}$ years, and the typical value is comparable to the age of the last universal common ancestor. Within this picture, the factor of $10^7$ to $10^8$ between the two histories is the ratio of the time an enzyme or a polymerase takes to complete a step to the mean time a processor has taken to complete a cycle since 1945. \newtext{Genomes, chips and software also double their complexity in comparable numbers of steps, although their doubling times differ by a factor of $10^8$. If the hypothesis is correct, the progress of machine intelligence is limited by sequential depth rather than by total computation, and the growth of training compute through width should bring diminishing returns.}

Maynard Smith and Szathm\'ary described the history of life as a sequence of major transitions in the way information is stored and transmitted \cite{MSS}. The passage of intelligence from carbon to silicon may be viewed as one more such transition, the first in which the elementary clock changed by many orders of magnitude.

The most important open questions are the role of human input in the digital lineage and the domain of validity of the hypothesis, which in its present form cannot describe human culture. A further question is whether a principled definition of the elementary step exists, for instance as the minimal irreversible operation that copies one bit. Finally, the form of the function $F(N)$ is unknown, and the doubling depths of Section~\ref{sec:checks} give a first indication of it.

{At the very beginning, life may be pictured as a random walker in a random medium, and information could start to accumulate only when copying and selection began to keep what chance had found. Then, in a lineage that copies and selects, information emerges as an inevitable consequence of the mere existence of time and of its passing, counted in pertinent elementary steps. One might even wonder, without putting much stock in the idea, whether the few billion billion (of order $10^{18}$) steps needed to reach intelligence are a property of intelligence itself, whatever its substrate.} We shall refrain from fantasizing any further.

\medskip

\noindent\newtext{\textbf{Declaration of AI use.} We conceived the central ideas and developed the arguments of this paper. Anthropic's Claude Opus 5.5 and Google's Gemini 4 Neon assisted with literature retrieval, data gathering, {drafting} and editing. We verified all results and take full responsibility for the final text.}

\end{document}